# Finite-size thermodynamics distinguishes multivalent binding architectures with identical liquid–liquid coexistence curves

Jose M. G. Vilar[1,2,*] and Leonor Saiz[3,*]

[1] Biofisika Institute (CSIC, EHU), University of the Basque Country, Bilbao, Spain

[2] Ikerbasque, Basque Foundation for Science, 48011 Bilbao, Spain

[3] Department of Biomedical Engineering, University of California, Davis, CA 95616, USA

[*] Corresponding authors   j.vilar@ikerbasque.org and lsaiz@ucdavis.edu

## Abstract

We derive exact finite-system partition functions that distinguish two multivalent binding architectures with identical bulk liquid–liquid coexistence curves. In a well-mixed model, homotypic bonds connect distinct molecules of one species, while complementary heterotypic bonds connect molecules of two different species. When the heterotypic association constant is twice the homotypic value, the equimolar mixture and the one-species system share the same leading association free-energy density and mass-action law. With the same free-volume reference, their symmetric coexistence curves coincide. The limiting ratio of the association partition functions factorizes into a site-matching factor and a factor from excluding intramolecular bonds. For eight tetravalent molecules in a constrained two-region model, the full-to-empty probability ratio for the dense region is 1.95 times as large for heterotypic as for homotypic binding. The probability of full occupancy rises from 29.12% to 37.76%. At fixed affinity and endpoint densities, the enhancement of the full-to-empty ratio approaches 1.88 as the molecule count grows. For the same eight molecules, order-one free-energy corrections reduce the relative errors in the predicted affinities at which the two endpoints are equally probable from 11.20% to 0.749% for homotypic binding and from 6.99% to 0.196% for heterotypic binding. These finite-size observables resolve molecular pairing rules that the common bulk coexistence curve leaves undetermined.

## Introduction

Saturable multivalent binding contributes to biomolecular condensation (1–4), the assembly of patchy and DNA-functionalized colloids (5, 6), and the formation of macromolecular assembly networks (7, 8). Each binding site can participate in at most one bond, while molecular pairing rules specify which sites can bind to one another. Two contrasting examples are homotypic binding between molecules of the same species and complementary heterotypic binding between distinct species. Together, site saturation and pairing specificity constrain the allowed bonding configurations. Their statistical weights determine equilibrium bond populations and molecule-count distributions.

Research on saturable association has connected molecular binding to collective equilibrium behavior from the thermodynamic limit down to systems containing few molecules. Bulk theories have been used to describe binding through the fractions of unbound sites (9–12). Models of heteroassociative polymers, solubility products, and patchy colloids have linked these interactions to phase behavior (5, 13–15). In the thermodynamic limit, the extensive part of the free energy determines coexistence curves and saturation concentrations. Finite-system theories have quantified deviations from bulk association laws in self-assembly, binding, and monomer–dimer statistics (16–19). Studies of complementary-sticker and associative-polymer models have established the importance of molecular pairing rules and of competition between intra- and intermolecular contacts (6, 20, 21), while exact models of macromolecular networks have shown how molecular configurations shape equilibrium statistics (7, 22). Spatial simulations and nucleation theories have addressed geometrical and kinetic effects, finite-droplet thermodynamics, and the role of fluctuations (23–26). Small assemblies are now experimentally accessible, with individual nanocondensates that can be observed and quantified directly (27). Bulk composition and tie-line measurements provide methods for inferring molecular interactions (28–31), while clusters have been observed below the saturation concentration (32).

We ask which signatures of molecular pairing rules persist when the leading bulk association thermodynamics is held fixed. We derive exact finite-system partition functions and identify the leading architecture-dependent terms beyond the extensive association free energy. This comparison isolates the pairing information that bulk coexistence curves do not resolve.

We study two architectures with the same total molecule number and valence. In homotypic association, identical molecules carry mutually compatible sites, with bonds permitted only between different molecules. In complementary heterotypic association, equal numbers of A and B molecules bind exclusively across species. Setting the heterotypic association constant to twice the homotypic value gives the same leading bulk association free-energy density, mass-action law, and coexistence curve along the equimolar composition branch. The leading ratio of the association partition functions factorizes into a site-matching factor and an intramolecular-exclusion factor. At fixed positive affinity, density, and valence, this ratio approaches a constant different from unity as the molecule count $N$ increases.

We establish the quantitative consequences of this factorization in homogeneous systems and a constrained two-region allocation model. For eight tetravalent molecules, the full-to-empty probability ratio for the dense region is 1.95 times as large for complementary as for homotypic association. At fixed affinity and densities, the enhancement approaches 1.88 as $N \to \infty$. For eight molecules, the homotypic crossover affinity exceeds the heterotypic value by 20.5% on the matched scale. At each crossover the full and empty states are equally probable. Including both order-one terms predicts the two crossover affinities to within 0.75% of exact counting, improving accuracy by factors of 15–36 over the leading bulk approximation.

## Exact site matching and finite-system mass action

We consider $N$ molecules, each with $n$ distinguishable binding sites, in a well-mixed volume $V$. Each site participates in at most one bond, a reversible pairing of two sites, and each allowed contact carries the dimensionless weight $K/V$. The association constant $K$ has units of volume and incorporates the microscopic bonding volume and binding energy. The model assigns the same weight to a contact irrespective of prior bond formation.

For heterotypic association, $N_A$ molecules of species A bind $N_B$ molecules of species B through complementary sites. Let $m$ denote the number of bonds in a configuration. Selecting $m$ sites from each species and matching them in $m!$ ways gives

$$Z_{\text{het}}(N_A, N_B; V) = \sum_{m=0}^{n\min(N_A,N_B)} \binom{nN_A}{m} \binom{nN_B}{m} m! \left(\frac{K_{\text{het}}}{V}\right)^m. \tag{1}$$

This is the independent-sticker factor used in Ref. (20). For homotypic binding, each site can bind only to a site on a different molecule. The corresponding association polynomial is

$$Z_{\text{hom}}(N;V) = \sum_{m=0}^{\lfloor nN/2 \rfloor} A_{N,n}(m) \left(\frac{K_{\text{hom}}}{V}\right)^m. \tag{2}$$

The integer $A_{N,n}(m)$ counts matchings that exclude intramolecular bonds. To compute it, let $U(p,j) = p!/[2^j j!\,(p-2j)!]$ count unrestricted matchings of $j$ pairs among $p$ sites. The coefficient $b_k$ of $z^k$ in the polynomial below counts sets of $k$ disjoint intramolecular pairs. Fixing those pairs leaves $nN - 2k$ sites for the remaining bonds. Inclusion–exclusion gives

$$b_k = [z^k]\left(\sum_{j=0}^{\lfloor n/2 \rfloor} U(n,j) z^j\right)^N, \quad A_{N,n}(m) = \sum_{k=0}^{m} (-1)^k b_k U(nN-2k, m-k).$$

For example, two divalent molecules have four one-bond matchings and two two-bond matchings, giving $Z_{\text{hom}} = 1 + 4K_{\text{hom}}/V + 2(K_{\text{hom}}/V)^2$.

Both sums exactly count the allowed bonding patterns in a well-mixed system. They include cycles and repeated contacts between distinct molecules, with the same independent $K/V$ weight for every contact. Spatially tethered sites can introduce correlated localization costs, as illustrated by the separate molecular-dimer channel in Ref. (20).

Exact finite-system mass action makes these restrictions explicit. Let $F = nN - 2m$ denote the total number of free sites and $f_i$ the number on homotypic molecule $i$. Deleting a marked bond gives a matching with two free sites available for its reinsertion. In an equimolar mixture ($N_A = N_B = N/2$, even $N$), each species has $F/2$ free sites, giving $F^2/4$ possible insertions. For homotypic binding, the count is $\sum_{i<j} f_i f_j$. Weighting each insertion by $K/V$ at matched affinities $\kappa = K_{\text{hom}} = K_{\text{het}}/2$ gives

$$\begin{aligned} \langle m \rangle_{\text{het}} &= \frac{\kappa}{2V} \langle F^2 \rangle_{\text{het}}, \\ \langle m \rangle_{\text{hom}} &= \frac{\kappa}{2V} \langle F^2 - \sum_i f_i^2 \rangle_{\text{hom}}. \end{aligned} \tag{3}$$

The two identities have the same free-site mean-square structure, but their expectations are evaluated in different ensembles. The homotypic identity subtracts the forbidden same-molecule contribution $\sum_i f_i^2 = \sum_i f_i + \sum_i f_i(f_i - 1)$, separating the single-site diagonal, already present for monovalent molecules, from pairs of distinct sites on a multivalent molecule. Both identities recover the common bulk mass-action law. The two parts of the subtraction make separate contributions to the finite bond-number difference in Eq. (8).

## Matched bulk thermodynamics and coexistence

Let $\rho = N/V$ be the total molecule density, $u$ the bulk free-site fraction and $q = n\rho(1-u)/2$ the mean bond density. At fixed valence, $\sum_i f_i^2$ grows at most linearly with $N$. The relative fluctuations of $F$ vanish at the regular saddle. In the thermodynamic limit, both identities in Eq. (3) then give

$$\kappa = K_{\text{hom}} = K_{\text{het}}/2, \quad 1 - u = \kappa n \rho u^2. \tag{4}$$

Evaluating the leading logarithm of either association sum at this solution gives the common free-energy density $\beta f_{\mathrm{assoc}} = n\rho[\ln u + (1-u)/2]$. This recovers the independent-site form of Wertheim’s first-order thermodynamic perturbation theory (TPT1) (9–12). Here $\beta = (k_{\mathrm{B}}T)^{-1}$.

We use the same free-volume mean-field reference $\Phi = 1 - v\rho$ for both systems, with excluded volume $v$ and single-molecule standard-state factor $\gamma$ in units of inverse volume. The homotypic reference contribution is $\beta f_{\mathrm{ref}} = \rho[\ln(\rho/(\gamma\Phi)) - 1]$. At equal composition the mixture adds only the ideal entropy of mixing, giving $f_{\mathrm{het}}(\rho/2, \rho/2) = f_{\mathrm{hom}}(\rho) - k_{\mathrm{B}}T\rho\ln 2$.

Equimolar composition minimizes the mixture free energy at each total density. For species $i$ with density $\rho_i$, the unbound fraction is $u_i = 1 - q/(n\rho_i)$, where the A–B bond density satisfies $q = K_{\mathrm{het}}(n\rho_A - q)(n\rho_B - q)$. At equilibrium the chemical potentials satisfy $\beta(\mu_A - \mu_B) = \ln(\rho_A/\rho_B) + n\ln(u_A/u_B)$. This expression is positive for $\rho_A > \rho_B$ and negative for $\rho_A < \rho_B$. Each phase can attain its minimum at equal composition while satisfying the equimolar overall constraint. The linear mixing term leaves the pressure, common-tangent densities and density spinodals unchanged. We choose volume units with $v = 1$ in the numerical examples.

The common osmotic pressure and the homotypic chemical potential are

$$
\begin{aligned}
\beta\Pi &= \frac{\rho}{1 - v\rho} - \frac{n\rho}{2}(1-u), \\
\beta\mu_{\mathrm{hom}} &= \ln(\rho/\gamma) - \ln(1 - v\rho) + \frac{v\rho}{1 - v\rho} + n\ln u.
\end{aligned}
\tag{5}
$$

Equality of pressure and chemical potential determines coexistence. At $\kappa = 7$ and $n = 4$, both architectures have dilute and dense coexistence densities of 0.01172 and 0.3100. The spinodal densities, obtained from $\partial\Pi/\partial\rho = 0$, are 0.03215 and 0.2080. The shared binodal and spinodal in Fig. 2(b) provide the bulk reference for resolving architecture-dependent finite-size statistics.

## Pairing rules generate two order-one counting factors

At matched affinity, the two architectures share the extensive term $S = -nN\ln u - nN(1-u)/2$ in the logarithm of the association partition function but retain distinct order-one terms. Writing $\alpha \in \{\mathrm{hom,het}\}$ for the architecture, the fixed-density, fixed-valence expansion at finite positive affinity and a regular interior saddle is

$$
\begin{aligned}
\ln Z_\alpha &= S + C_\alpha(u) + O(N^{-1}), \\
C_{\mathrm{het}} &= -\frac{1}{2}\ln[u(2-u)], \\
C_{\mathrm{hom}} &= -\frac{1}{2}\ln(2-u) - \frac{n-1}{2}(1-u).
\end{aligned}
\tag{6}
$$

The site-matching contribution follows from the prefactors of the two bond-number sums. Write $M = nN$ and $m_* = M(1-u)/2$. At this saddle the leading log summands for complementary matching and unrestricted matching of all sites have the same second derivative $-a$, where $a = 1/m_* + 4/(Mu)$. Stirling’s formula gives prefactors $1/(u\sqrt{2\pi m_*})$ for Eq. (1) and $1/\sqrt{2\pi m_* u}$ for the unrestricted coefficient $U(M, m_*)$. Multiplying each by the common Gaussian width factor $\sqrt{2\pi/a}$ gives $1/\sqrt{u(2-u)}$ and $1/\sqrt{2-u}$, respectively. Dividing the unrestricted prefactor by the complementary one gives $\sqrt{u}$.

Excluding intramolecular pairs supplies the second factor. Let $X$ count the forbidden bonds in a uniform unrestricted matching with $m$ bonds. Of the $M(M-1)/2$ possible pairs, $B = N\binom{n}{2}$ lie on a single molecule. Any specified set of $k$ disjoint pairs occurs with probability $2^k(m)_k/(M)_{2k}$, where $(x)_k$ is the falling factorial. For fixed $k$ and $n > 1$, the number of ordered $k$-tuples of disjoint forbidden pairs is $B^k[1 + O(N^{-1})]$. As $m/M$ approaches $(1-u)/2$, the factorial moments of $X$ approach those of a Poisson variable of mean $\lambda = (n-1)(1-u)/2$. For $n = 1$, $X = 0$ identically.

The probability of zero forbidden bonds supplies the factor $e^{-\lambda}$. For $n > 1$ and fixed bond fraction near the saddle, each successive forbidden pair rules out only a bounded number of other pairs. Expanding the pair count and the falling factorials gives a relative error $O(k^2/N)$ in the Poisson factorial moments for $k$ up to order $\ln N$. The inclusion–exclusion series weights these moments by $(-1)^k/k!$, with a truncation error bounded by the magnitude of the next term. This gives an $O(N^{-1})$ correction to the zero-count probability at fixed bond fraction. Gaussian summation about the regular saddle preserves this order. Combining the two factors gives

$$\frac{Z_{\mathrm{hom}}}{Z_{\mathrm{het}}} = \sqrt{u}\, e^{-\lambda}[1 + O(N^{-1})], \quad \lambda = \frac{(n-1)(1-u)}{2}. \tag{7}$$

The site-matching factor $\sqrt{u}$ compares the complete graph of sites with the complete bipartite graph of complementary sites. The intramolecular-exclusion factor $e^{-\lambda}$ restricts the former to a complete $N$-partite graph with one part per molecule. The resulting association free-energy difference has a finite, nonzero limit, while the difference per molecule decreases as $1/N$. At $N = 128$, the maximum absolute error in $\ln Z_\alpha$ from Eq. (6) is 0.00846 across both architectures, $n = 3,4,6$, $\rho = 1/12,0.4$, and $\kappa = 3,7,30$ (36 tests).

The identity $\langle m \rangle_\alpha = \partial \ln Z_\alpha / \partial \ln \kappa$ connects these terms to bond populations. From Eq. (4), $\partial u / \partial \ln \kappa = -u(1-u)/(2-u)$. Differentiating the regular saddle expansion for the log ratio in Eq. (7) gives

$$\langle m \rangle_{\mathrm{het}} - \langle m \rangle_{\mathrm{hom}} = \frac{(1-u)[1 + (n-1)u]}{2(2-u)} + O(N^{-1}). \tag{8}$$

The positive leading excess for integer $n \geq 1$ and $0 < u < 1$ separates into a site-matching term $(1-u)/[2(2-u)]$ and an intramolecular-exclusion term $(n-1)u(1-u)/[2(2-u)]$. The same split follows from Eq. (3). The two free-site variances have the same leading term. In the homotypic subtraction, the single-site diagonal contributes $nNu + O(1)$ and the distinct-site term contributes $Nn(n-1)u^2 + O(1)$. Linearizing the squared mean about $nNu$ multiplies the sum of these contributions by $\kappa/[2V(1 + 2\kappa n\rho u)]$, where $1 + 2\kappa n\rho u = (2-u)/u$. Only the diagonal survives at $n = 1$, where the comparison reduces to homodimerization versus complementary heterodimerization (19).

At $n = 4$, $\rho = 0.4$, and $\kappa = 7$, the two contributions are 0.2131 and 0.1646. Intramolecular exclusion accounts for 43.6% of the limiting bond-number excess of 0.3776. Exact counting at $N = 8$ gives 12.069 heterotypic and 11.670 homotypic mean bonds, an excess of 0.399 (3.4% relative to homotypic binding). The exact excess is 0.3789 at $N = 128$ (Fig. 1). At this size, Eq. (8) agrees with the exact excess to within 0.84% over 30 combinations of $n = 1,2,3,4,6$, $\rho = 1/12,0.4$, and $\kappa = 1,7,30$.

At fixed density and affinity, the total bond-number excess approaches a nonzero constant, whereas the excess per molecule decreases as $1/N$. Increasing affinity at fixed even $N$ ultimately saturates both architectures at $nN/2$ bonds and eliminates their difference. Taking $N \to \infty$ first gives the subsequent strong-affinity limit $1/4$. The factorization in Eq. (7) determines the leading bond-number difference through differentiation with respect to $\ln\kappa$ and the limiting architecture enhancement factor through comparison at two densities. Predicting each absolute crossover affinity additionally requires the individual terms $C_\alpha$ in Eq. (6).

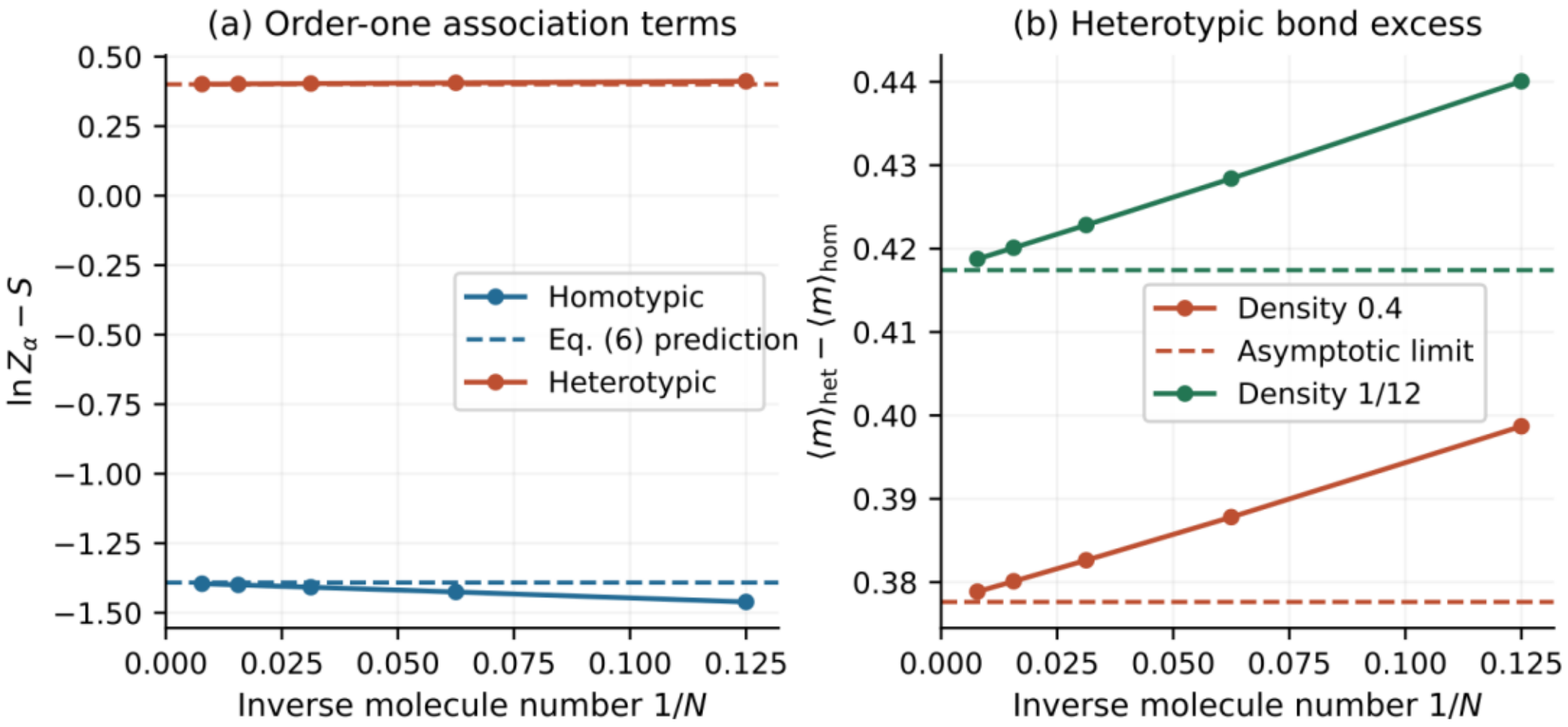

**Figure 1. Molecular partner restrictions produce distinct homogeneous finite-size statistics. (a)** Exact $\ln Z - S$ at $n = 4$, $\rho = 0.4$, and $\kappa = 7$. Dashed lines show Eq. (6). **(b)** Exact heterotypic mean-bond excess versus inverse molecule number at $\rho = 0.4$ and $\rho = 1/12$. Dashed lines show Eq. (8). All calculations use a single homogeneous volume.

## Finite-size molecule-count distributions in two-region ensembles

We compare molecule-count distributions in a constrained two-region ensemble. The dense region contains $s$ molecules at prescribed density $1/v_c$ and has volume $V_c = sv_c$. The remaining $N - s$ molecules occupy the complementary volume $V_d = V - sv_c$. We set $w = V/N$ and require $v < v_c < w$. Full occupancy ($s = N$) places all molecules in the dense region. Empty occupancy ($s = 0$) leaves all molecules dispersed throughout $V$. Each region is well mixed, and bonds form only within regions.

For a region of volume $U$, let $\Phi_r = 1 - vr/U$ be the free-volume fraction at molecule count $r$. The single-region partition functions are

$$
\begin{aligned}
Q_{\mathrm{hom}}(r; U) &= \frac{(U\gamma\Phi_r)^r}{r!} Z_{\mathrm{hom}}(r; U), \\
Q_{\mathrm{het}}(i, j; U) &= \frac{(U\gamma\Phi_{i+j})^{i+j}}{i!\, j!} Z_{\mathrm{het}}(i, j; U).
\end{aligned}
$$

An empty region has unit weight, including $Q_{\text{hom}}(0;0) = Q_{\text{het}}(0,0;0) = 1$. We treat the allocation as a discrete state variable. The reference ensemble assigns unit multiplicity to each allocation and zero interfacial penalty. For heterotypic binding we sum over all allocations of $i$ A molecules and $j$ B molecules with $i + j = s$ and $0 \leq i, j \leq N/2$. The weights and probabilities of occupancy $s$ are

$$
\begin{aligned}
W_{\text{hom}}(s) &= Q_{\text{hom}}(s; sv_c) Q_{\text{hom}}(N - s; V - sv_c), \\
W_{\text{het}}(s) &= \sum_{i+j=s} Q_{\text{het}}(i, j; sv_c) Q_{\text{het}}(N/2 - i, N/2 - j; V - sv_c), \\
P_{\alpha}(s) &= \frac{W_{\alpha}(s)}{\sum_{t=0}^{N} W_{\alpha}(t)}.
\end{aligned}
\tag{9}
$$

The full and empty macrostates compare two imposed homogeneous densities. At $\kappa = 7$, $n = 4$, $v_c = 2.5$ and $w = 12$, the full density $1/v_c = 0.4$ exceeds the dense coexistence density of 0.3100. The dispersed density $1/w = 1/12$ lies inside the bulk spinodal interval $(0.03215, 0.2080)$. The well-mixed constraint maintains this homogeneous dispersed state. The endpoint crossover equates the probabilities of these two allocations, whereas bulk coexistence requires equal pressures and chemical potentials.

For eight tetravalent molecules at $\kappa = 7$ and $V = 96$, complementary binding increases the full-occupancy probability from 29.12% to 37.76%, a gain of 8.64 percentage points or 29.7% relative to homotypic binding (Fig. 2(a)). The heterotypic count distribution exhibits even–odd structure because locally balanced A and B populations favor even occupancies.

At $\kappa = 50$, the ordering of the normalized full-occupancy probabilities reverses (96.624% homotypic versus 96.183% heterotypic), although the heterotypic full-to-empty probability ratio remains 1.758 times the homotypic value. Intermediate occupancies carry 3.466% of the heterotypic probability versus 2.757% of the homotypic probability. This redistribution accounts for the reversal despite the common bulk binodal and spinodal curves (Fig. 2(b)).

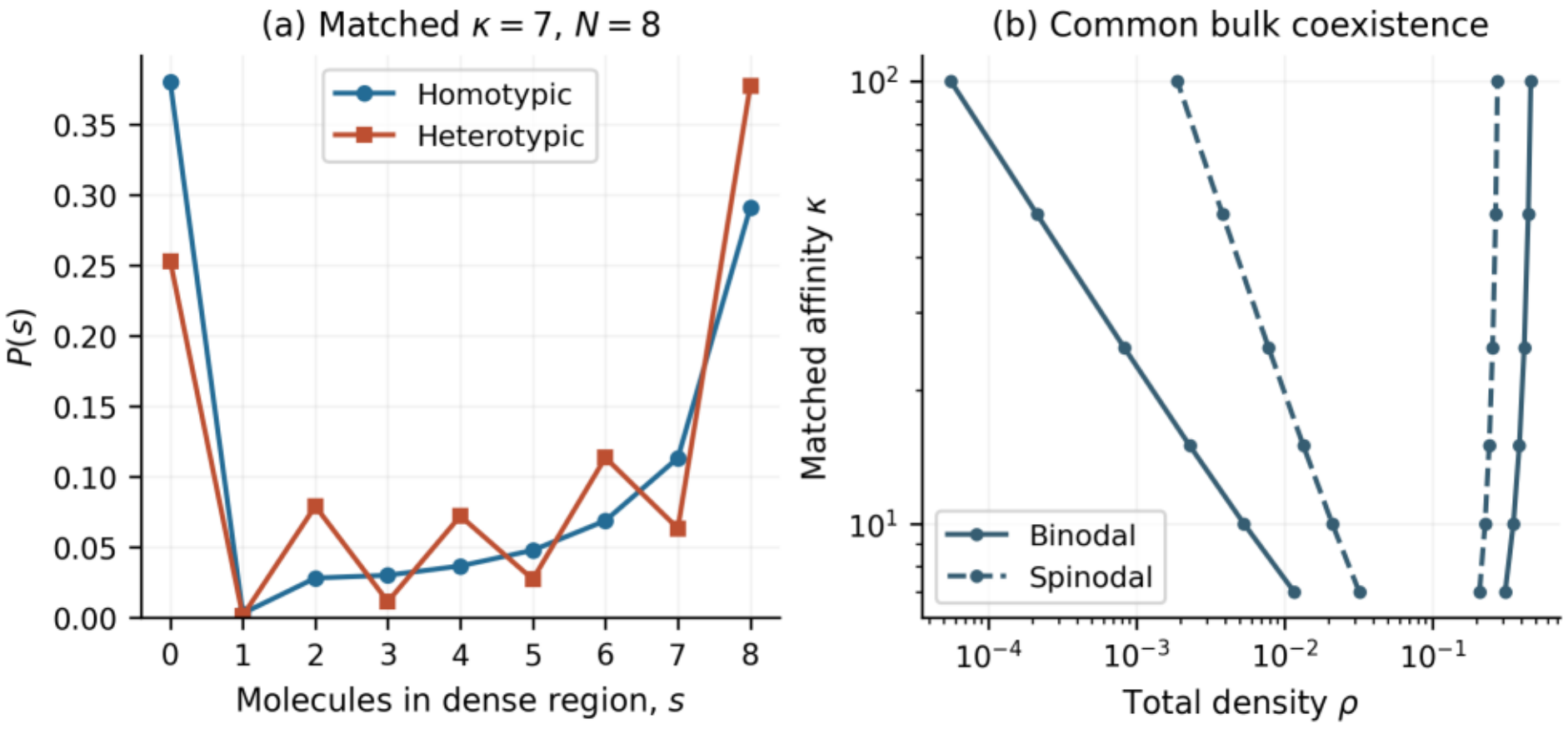

**Figure 2. Distinct finite-size distributions for architectures with matched bulk coexistence curves. (a)** Exact total dense-region count distributions for $N = 8$, $n = 4$, $\kappa = 7$, $v = 1$, $V = 96$, and $v_c = 2.5$. Heterotypic probabilities sum all species allocations with the same total count. **(b)** Common symmetric binodal (solid) and spinodal (dashed). At $n = 4$, $v = 1$, and $\kappa = 7$, the shared dilute and dense coexistence densities are 0.01172 and 0.3100, with spinodal densities 0.03215 and 0.2080. Points indicate computed states and lines guide the eye. The endpoint densities in **(a)** are $1/v_c = 0.4$ (full macrostate) and $1/w = 1/12$ (empty-macrostate reference).

Complementary binding also favors joint accumulation of both species in either of two equal, fixed-volume compartments. For four A and four B molecules distributed between compartments of equal fixed volume $V/2 = 48$, the unnormalized statistical weight of an allocation with $i$ A molecules and $j$ B molecules in the first compartment is $\omega_{\text{het}}^{\text{fixed}}(i,j) = Q_{\text{het}}(i,j;V/2)Q_{\text{het}}(4-i,4-j;V/2)$ . The probability of complete colocalization in either compartment, $P(0,0) + P(4,4)$, increases from 0.398% at $K_{\text{het}} = 0$ to 53.73% at $K_{\text{het}} = 10$ and 96.24% at $K_{\text{het}} = 100$. The central maximum at $(2,2)$ gives way to two symmetry-related maxima by $K_{\text{het}} = 5$ (Fig. 3). Strong heterotypic association produces two modes of joint A–B accumulation even when compartment volumes are fixed.

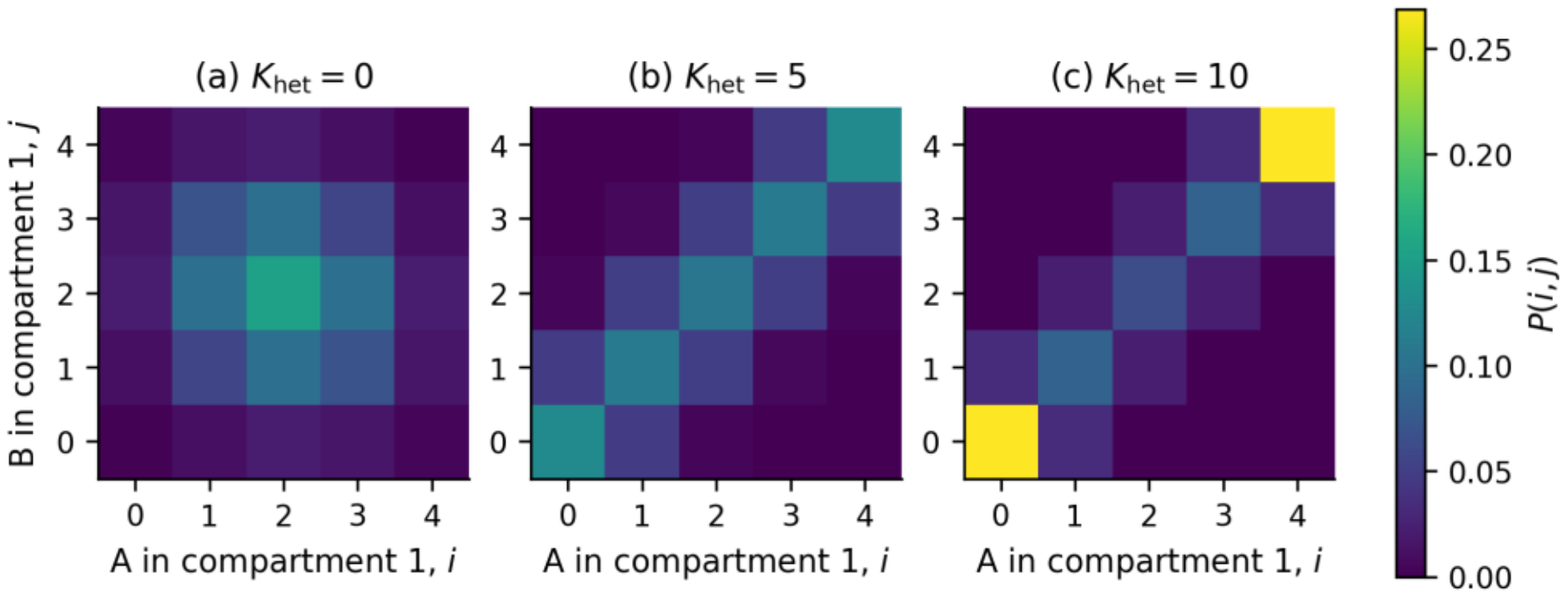

**Figure 3. Heterotypic association drives joint A–B accumulation in two equal fixed-volume compartments.** Exact joint allocation probabilities at $K_{\text{het}} = 0,5,10$ for $N_A = N_B = 4$, $n = 4$, $v = 1$, and $V_1 = V_2 = 48$. The axes give the numbers $i$ and $j$ of A and B molecules in compartment 1. The remaining $4 - i$ A and $4 - j$ B molecules occupy compartment 2. Equal volumes make the two complete-colocalization configurations symmetry-equivalent, with high-affinity maxima corresponding to all molecules occupying either compartment. Bonds form within, but not between, compartments.

## Endpoint probability ratios and crossover scaling

The order-one terms determine how molecular pairing affects both the relative weights of the endpoints and the affinities at which these weights coincide. Let $R_\alpha = P_\alpha(N)/P_\alpha(0)$. The factorials and standard-state factors cancel between the endpoints within each architecture. With the fixed molecule counts implicit in $Z_\alpha$, Eq. (9) gives

$$R_\alpha = \left(\frac{v_c - v}{w - v}\right)^N \frac{Z_\alpha(Nv_c)}{Z_\alpha(Nw)}.$$

The enhancement factor $R_{\text{het}}/R_{\text{hom}}$ is independent of the normalization over intermediate occupancies. Let $u_c$ and $u_d$ be the free-site fractions from Eq. (4) at densities $1/v_c$ and $1/w$ for a common matched affinity $\kappa$. Evaluating Eq. (7) at the two densities gives

$$\mathrm{D} = \ln\frac{R_{\text{het}}}{R_{\text{hom}}} = \frac{1}{2}\ln\frac{u_d}{u_c} + \frac{n-1}{2}(u_d - u_c) + O(N^{-1}). \tag{10}$$

For $N = 8$, $n = 4$, $\kappa = 7$, $v_c = 2.5$, and $w = 12$, exact enumeration gives $R_{\text{hom}} = 0.7663$ and $R_{\text{het}} = 1.491$, showing that complementary binding increases the full-to-empty probability ratio by a factor of 1.946. Any positive factor depending only on occupancy and common to both architectures cancels in this ratio of ratios.

At the same affinity and densities, Eq. (10) predicts a limiting architecture enhancement factor of 1.880, combining factors of approximately 1.36 from the site-matching contribution and 1.38 from intramolecular exclusion. The limiting log contrast $\mathrm{D}_\infty = 0.6313$ contains a site-matching contribution of 0.3057 and an intramolecular-exclusion contribution of 0.3256, with exclusion accounting for 51.6% of the logarithmic contrast. The exact enhancement factor is 1.884 at $N = 128$, only 0.20% above the limit, demonstrating the predicted persistence of the relative endpoint contrast.

A finite crossover exists when the full-to-empty ratio rises through unity. For $v < v_c < w$, $R_\alpha$ starts below one at zero affinity. The derivative of $\ln R_\alpha$ with respect to $\ln \kappa$ equals the difference in mean bond counts at the two endpoints. The smaller volume has the larger bond weight and hence the larger mean bond count, since $\partial \langle m \rangle / \partial \ln(K/V)$ equals the bond-number variance. For even $N$ both architectures can saturate at $nN/2$ bonds. In the strong-binding limit, $R_\alpha$ tends to $[(v_c - v)(w/v_c)^{n/2}/(w - v)]^N$. A unique finite crossover exists precisely when this limit exceeds one.

Let $\kappa_{\times,\alpha}$ solve $R_\alpha = 1$ in the reference ensemble, and let $\kappa_\infty$ be the common solution obtained with $\ln Z_\alpha = S$. The derivative of the leading $\ln R_\alpha$ with respect to $\ln \kappa$ is $Nn(u_d - u_c)/2$. Expanding about $\kappa_\infty$ at fixed $w$ and $v_c$ gives

$$\ln \frac{\kappa_{\times,\alpha}}{\kappa_\infty} = -\frac{C_\alpha(u_c) - C_\alpha(u_d)}{Nn(u_d - u_c)/2} + O(N^{-2}). \tag{11}$$

Here $u_c$ and $u_d$ are evaluated at $\kappa_\infty$. The two corrections shift the thresholds in opposite directions. Equation (11) gives the leading $1/N$ shift. For small $N$ we solve the full nonlinear endpoint equality with $\ln Z_\alpha = S + C_\alpha$, retaining the affinity dependence of both terms.

For eight tetravalent molecules the exact homotypic crossover affinity is 7.54515, 20.5% above the heterotypic value of 6.26244 on the matched scale. The bulk prediction of 6.70034 gives absolute relative errors of 11.20% and 6.99%, respectively. Including the order-one terms gives 7.48862 and 6.27473, reducing the errors to 0.749% and 0.196%. Both approximations retain the same finite translational factors. The order-one terms improve the accuracy of the predicted crossover affinities by factors of 14.9 and 35.6 in this benchmark.

For the tetravalent benchmark, Eq. (11) gives leading logarithmic shifts of $0.9038/N$ for homotypic binding and $-0.5388/N$ for heterotypic binding. The thresholds approach the common limit from opposite directions, with their separation decreasing as $1/N$. At $N = 128$, the exact thresholds are 6.748 and 6.672, separated by 1.14% (Fig. 4). In the reference geometry neither architecture has a finite crossover at $n = 1,2$. For $n = 3,4,5,6$ the eight-molecule separations relative to the heterotypic value are 43.5%, 20.5%, 17.2%, and 16.0%, respectively. The largest separation occurs at valence three, the lowest valence that supports a crossover in this geometry.

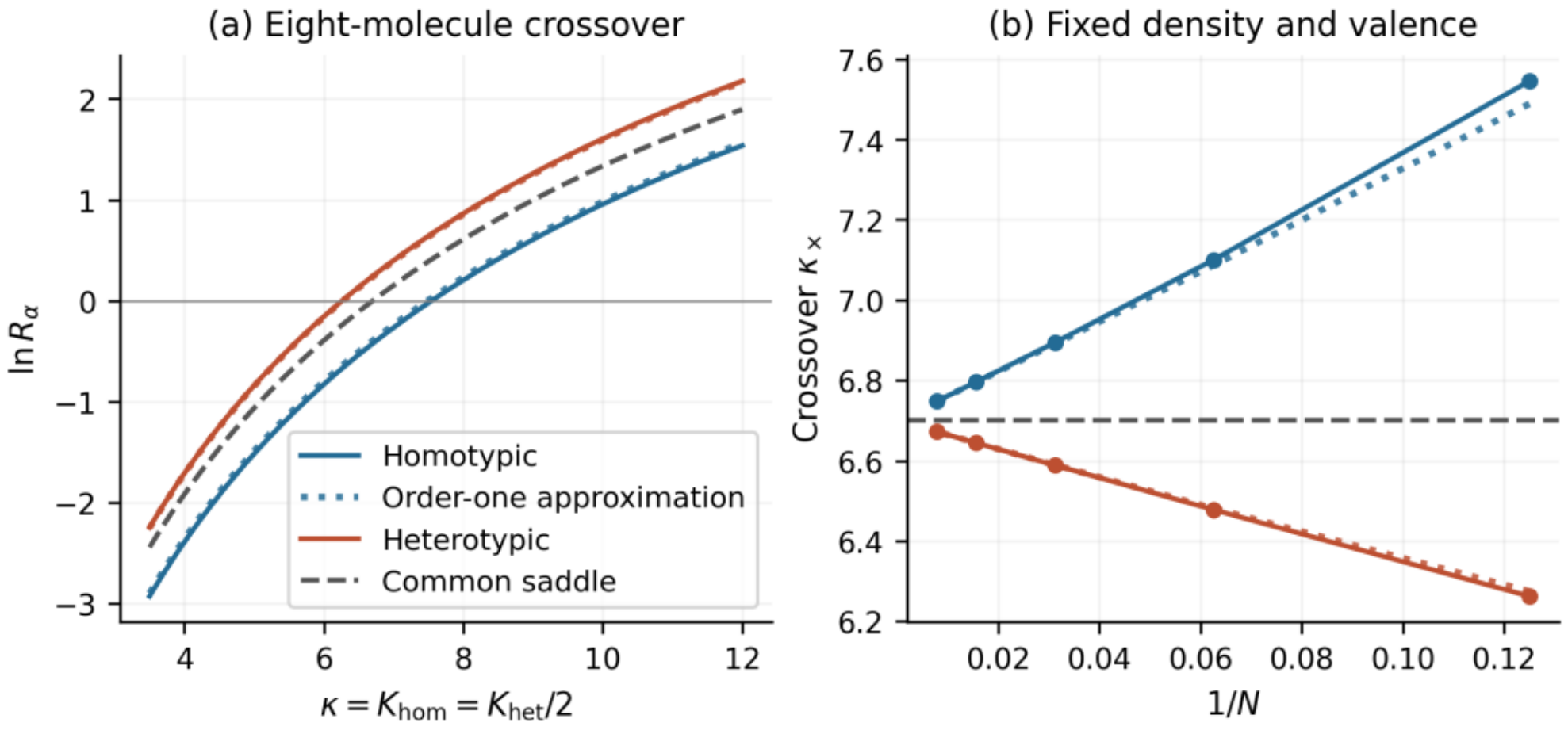

**Figure 4. Order-one terms explain architecture-dependent endpoint crossovers. (a)** Exact logarithm of the full-to-empty probability ratio $\ln R_\alpha$ for eight molecules (solid), predictions including the order-one terms (dotted), and the common leading saddle (dashed). **(b)** Exact crossover affinities and predictions including the order-one terms versus $1/N$. Both panels use $n = 4, v = 1, V = 12N$, and $v_c = 2.5$. The curves compare exact endpoint-weight equalities with the leading and order-one predictions.

Matching the endpoint ratio by adjusting the heterotypic affinity leaves a measurable difference between the complete occupancy distributions. With the homotypic reference fixed at $\kappa_{\mathrm{hom}} = 7$, we obtain $R_{\mathrm{het}} = R_{\mathrm{hom}}$ at the reduced heterotypic affinity $\kappa_{\mathrm{het}} = 5.824$. This adjustment preserves valence and geometry while relaxing the matched-bulk condition. Because the endpoint ratio increases strictly with affinity, this is the only candidate for reproducing the entire homotypic distribution. We compare the distributions using their overlap $\mathrm{O}$ and the total-variation distance $D_{\mathrm{TV}}$, the maximum absolute difference in probability assigned to any set of occupancies.

$$
\begin{aligned}
\mathrm{O} &= \sum_{s=0}^{N} \min\left[P_{\mathrm{hom}}(s), P_{\mathrm{het}}(s)\right] = 1 - D_{\mathrm{TV}}, \\
D_{\mathrm{TV}} &= \frac{1}{2}\sum_{s=0}^{N} \left|P_{\mathrm{het}}(s) - P_{\mathrm{hom}}(s)\right|.
\end{aligned}
\tag{12}
$$

For the eight-molecule system, adjusting the affinity increases the distributional overlap from 78.23% to 85.27%, reducing the total-variation distance from 0.2177 to 0.1473. Matching the endpoint ratios leaves 67.6% of the original distributional separation. The residual difference is particularly evident in adjacent occupancies. We find $P_{\mathrm{hom}}(4)/P_{\mathrm{hom}}(3) = 1.215$, compared with $P_{\mathrm{het}}(4)/P_{\mathrm{het}}(3) = 4.741$ after affinity rematching. This pronounced difference reflects the preference for similar numbers of complementary A and B molecules in the region. The complete occupancy distribution therefore provides an architecture-dependent equilibrium signature beyond that captured by a single effective association strength.

## Discussion and conclusions

Homotypic and complementary heterotypic architectures with identical leading bulk association thermodynamics and symmetric liquid–liquid coexistence curves retain distinct finite-size statistics. Their exact partition functions identify the site-matching factor $\sqrt{u}$ and the intramolecular-exclusion factor $e^{-\lambda}$. At the reference parameters, intramolecular exclusion accounts for 43.6% of the limiting bond-number excess at density 0.4 and 51.6% of the limiting logarithmic contrast between the endpoint ratios. At fixed association strength and densities, the architecture enhancement factor approaches 1.88 as $N \to \infty$, with factors of approximately 1.36 from the site-matching contribution and 1.38 from intramolecular exclusion. Unlike magic-number effects associated with stable stoichiometric complexes (33), this architecture dependence arises from the combinatorics of allowed bonding configurations with independent contact weights.

The same terms shift the finite-size endpoint crossovers from their common large-$N$ limit. Equation (11) gives the logarithmic shift as the negative of the difference $C_\alpha(u_c) - C_\alpha(u_d)$, divided by the leading endpoint difference in mean bond number, $nN(u_d - u_c)/2$. This extensive denominator produces the $1/N$ crossover shift. This mechanism is structurally analogous to finite-size equal-weight shifts at first-order transitions caused by nonextensive differences in competing statistical weights (34, 35). In the reference ensemble, the homotypic and heterotypic crossover affinities approach their common limit from opposite directions wherever a finite crossing exists.

The analytical terms give accurate predictions for the eight-molecule tetravalent benchmark, reducing crossover errors by factors of 14.9 and 35.6 relative to the leading bulk approximation, to below 0.75% for both architectures. The present analysis complements finite-size treatments of molecular binding, self-assembly, and nucleation (16–19, 24) by isolating the contribution from excluding contacts between sites on the same molecule. At fixed free-site fraction, the leading intramolecular-exclusion term is proportional to $n - 1$ and vanishes for monovalent binding. For eight molecules, the largest crossover separation among tested valences is 43.5% at $n = 3$. The architecture enhancement factor and total homogeneous bond-number excess approach nonzero limits, whereas the crossover separation and bond-number excess per molecule decrease as $1/N$.

The complete distributions of $s$, the number of molecules in the dense region, reveal pairing architecture beyond a single effective association strength. Adjusting the heterotypic affinity to match the homotypic endpoint probability ratio leaves 67.6% of the original total-variation distance between the distributions. The adjacent-count ratios remain distinct. We find $P_{\mathrm{het}}(4)/P_{\mathrm{het}}(3) = 4.741$, compared with $P_{\mathrm{hom}}(4)/P_{\mathrm{hom}}(3) = 1.215$, reflecting the even–odd structure of complementary binding. Bulk approaches infer molecular interactions from composition-dependent phase behavior and tie-line properties (28–31). The finite-size distributions provide complementary information at a specified overall composition, potentially accessible through species-selective measurements of individual nanocondensates (27).

At a fixed matched affinity, any positive occupancy weight common to both architectures cancels exactly from $R_{\mathrm{het}}/R_{\mathrm{hom}}$. The individual crossover affinities remain sensitive to the relative endpoint weights. In the eight-molecule benchmark, a common penalty of $1\,k_{\mathrm{B}}T$ on the full macrostate increases the homotypic and heterotypic crossover affinities by 34.3% and 32.9%, respectively. An interfacial cost that grows with system size can also change the scaling of the individual shifts in Eq. (11). Measuring the enhancement factor requires sampling both endpoints, particularly when either becomes rare as $N$ increases.

Homotypic and complementary heterotypic pairing rules also occur in idealized valence-limited systems, including patchy particles and DNA-functionalized colloids, when contacts between sites on the same particle are excluded (5, 6). The framework supports the interpretation of molecule-count and species-composition statistics of nanocondensates (27) and clusters in subsaturated solutions (32), given suitable descriptions of region volumes and molecular detection. Extensions to spatially organized assemblies can incorporate linker-dependent constraints and restrictions on connectivity (20, 21, 23, 24, 36). The equilibrium distributions may also provide reference states for chaperone-mediated regulation and fibrillar remodeling (37–39). The closed-form order-one terms identify molecular pairing information absent from the extensive association free energy and establish finite-size equilibrium statistics as a quantitative probe of multivalent binding architecture.

# Acknowledgments

J.M.G.V. acknowledges support from Ministerio de Ciencia, Innovación y Universidades (Grant PID2024-160016NB-I00 funded by MICIU/AEI/10.13039/501100011033 and by ERDF/EU).

# Author declarations

## Conflict of interest

The authors have no conflicts to disclose.

## Author contributions

J.M.G.V. and L.S. jointly designed the research, developed the methodology, performed the research, analyzed the data, and wrote and revised the manuscript.

# Data availability

All numerical results follow from the model equations and parameter values given in this article. We evaluated the homotypic matching coefficients by integer inclusion–exclusion and the heterotypic coefficients from Eq. (1). We evaluated the sums using logarithmic weights and located crossovers by solving $\ln R_\alpha = 0$. The calculations require no external datasets.